\documentclass[letterpaper,twocolumn,10pt]{article}
\usepackage{usenix}
\usepackage{xurl}
\usepackage{booktabs}
\usepackage{xspace}
\usepackage{enumitem}
\usepackage{needspace}
\usepackage{tikz}
\usepackage{amsmath} 
\usepackage{xcolor} 
\usepackage{subcaption}
\usepackage{pifont}
\usepackage{titlesec}

\titlespacing*{\section}{0pt}{2mm}{0.5mm}
\titlespacing*{\subsection}{0pt}{1mm}{0.25mm}
\titlespacing*{\subsubsection}{0pt}{1mm}{0.25mm}

\setlist{nosep}

\newcommand{\sysname}{{\sf ASU}\xspace}
\renewcommand{\paragraph}[1]{\noindent\textbf{#1}}

\begin{document}
\title{Jumpin' Jack Flash: Enabling Long-context Decoding at Scale with \sysname\thanks{This paper is accepted to appear in The 25th USENIX Conference on File and Storage Technologies (FAST '27).}}

\author{
Chenxuan Yao, Longfei Luo, Erci Xu, Yuchong Hu, Yixiao Gao, Jun Liu, Gong Zhang,\\
Shai Aviram Bergman, and Ji Zhang.
}

\maketitle
\begin{abstract}
Long-context LLM serving requires substantial KV-cache capacity, making SSDs an attractive storage tier beyond HBM and DRAM. Sparse attention reduces decode-time KV-read bandwidth demand by accessing only a small subset of historical KV entries at each step, making SSD offloading feasible while storing the full attention KV cache. However, existing work falls short at datacenter scale because of insufficient SSD IOPS, high tail latency, and limited scale-out efficiency.

In this paper, we present \sysname (AI Storage Unit) and its companion runtime, co-designed for datacenter-scale sparse KV serving. On the hardware side, we build a storage unit that combines a high-throughput controller with a flash backend that uses intra-device replication and contention-aware routing to sustain multi-million-IOPS KV accesses while mitigating tail latency. On the software side, \sysname Runtime includes a connector that directly submits batched KV requests to the device and a scheduler that uses dual micro-batch pipelining to overlap KV retrieval with decode-time computation. We build \sysname as a custom storage prototype and integrate its runtime with vLLM. Microbenchmarks show that our \sysname prototype achieves up to 8~MIOPS and exhibits a P99.99 read latency of 289~$\mu$s. On end-to-end evaluation, it achieves up to $6.25\times$ higher throughput than HBM-only serving under long-context workloads.
\end{abstract}
\section{Introduction}

Large language models (LLMs) seem to be the best thing since sliced bread, revolutionizing document understanding~\cite{zhang-etal-2024-benchmarking,brown2020language}, code generation~\cite{zhang-etal-2024-codeagent,openai2025codex}, and long-running agents~\cite{pan2026kvflow,anthropic2025longrunning}. The wide adoption of LLMs in real-world applications has led to an increasing demand for long-context inference, from thousands (e.g., 2K tokens for GPT-3~\cite{brown2020language}) to millions (e.g., 1M tokens for GLM-5.2~\cite{glm52}). This, in turn, increases the required \textit{KV-cache capacity}. For example, GLM-5.2 requires approximately 3~TB of BF16 storage when serving 16 concurrent 1M-token sequences for both KV cache and model weights~\cite{glm52}. This far exceeds the capacity of a single accelerator's HBM and places substantial pressure on host DRAM, making SSDs a promising cost-effective storage tier for the KV cache~\cite{zheng2026solidattention,wang2026swarm}.

Existing inference systems increasingly incorporate SSDs into the KV-cache hierarchy, primarily to persist and reuse KV caches for shared prefixes across requests during prefilling~\cite{qin2024mooncake,liu2025lmcacheefficientkvcache,gao2024cost,chen2025impress}. Offloading the KV cache to SSDs during \textit{decoding} remains challenging, as conventional attention  accesses the entire historical KV cache at every step, demanding more bandwidth than SSDs can provide. Sparse attention, which is widely adopted in recent flagship LLMs~\cite{deepseekv32,glm52,lai2026minimaxsparseattention,gao2026mimosparse}, makes decode-time SSD offloading more feasible. Specifically, the entire KV cache can be stored on SSDs, while sparse attention accesses only a small subset of KV entries at each decoding step (e.g., 2K out of 1M entries~\cite{deepseekv32,glm52}). This \emph{full-store, sparse-read} pattern preserves the capacity advantage of SSDs while substantially reducing SSD bandwidth requirements. Existing work, such as SolidAttention~\cite{zheng2026solidattention}, exemplifies the practicality of offloading decode-time KV cache to SSDs on memory-constrained personal computers. This raises a natural question: can SSD-backed sparse KV offloading scale from single-request inference on memory-constrained PCs to highly concurrent datacenter-scale (\textit{DC-scale}) serving?

However, existing work falls short under DC-scale serving. First, we find that SolidAttention incurs an 80.6\% throughput drop under DC-scale serving, because a single SSD~\cite{huawei_oceandisk_300p,solidigm_ps1010,micron9550} cannot meet the required IOPS and tail latency. Moreover, we observe that scaling out with more SSDs remains insufficient, as provisioning $5\times$ SSDs improves throughput by only about $2\times$, with performance limited by intra-SSD contention (e.g., read-write contention). These limitations show that simply using existing stack is insufficient, motivating a hardware-software co-designed stack for DC-scale decoding with SSDs.

We target \emph{throughput-oriented decoding} at DC scale (e.g., reinforcement-learning rollout~\cite{zhong2025rlhfuse,hu2024openrlhf} and offline inference~\cite{sheng2023flexgen,jang2026cost}) in this paper, and propose \sysname (\textbf{A}I \textbf{S}torage \textbf{U}nit) with \sysname Runtime, co-designed for LLM decoding:
\begin{itemize}[nosep,leftmargin=11pt]
\item On the hardware side, \sysname consists of a controller and flash backend. To sustain the multi-million-IOPS KV requests, we employ around 100 lightweight programmable cores inside the controller to form a three-level hierarchy of request processing. To mitigate tail latency, we employ intra-device replication and contention-aware routing to provide alternative flash I/O paths.
\item On the software side, \sysname Runtime consists of a connector and a scheduler. To reduce submission overhead, we design a connector that exposes the SSD's native KV interface and batches multi KV requests into a single command. To hide NAND latency, we use a scheduler that overlaps the KV retrieval of one micro-batch with the computation of the other across layers.
\end{itemize}

\needspace{5\baselineskip}
We have built \sysname as a custom storage prototype and integrated \sysname Runtime with vLLM~\cite{vllmascend} for DC-scale sparse-KV decoding. We extensively evaluate \sysname against HBM-only serving, DRAM offloading, and commercial SSD offloading on GLM-5.2 and DeepSeek V3.2. Microbenchmarks show that our \sysname prototype achieves up to 8~MIOPS random reads and exhibits a P99.99 read latency of 289~$\mu$s under concurrent background writes. End-to-end, decoding with our \sysname prototype can achieve up to 6.25$\times$ higher throughput, as well as reduces the cost per token by up to 74.9\% compared with HBM-only serving. Currently, we have made our \sysname proof-of-concept testbeds available to a small group of customers and are actively working on extending support to additional sparse-attention architectures, including MiniMax Sparse Attention (MSA~\cite{lai2026minimaxsparseattention}) and MiMo HySparse~\cite{gao2026mimosparse}, in the hope that \sysname can become a widely adopted solution for high-throughput sparse-KV decoding at DC scale.
\section{Background}
Modern LLM serving increasingly relies on long context windows, from 2K tokens in GPT-3~\cite{brown2020language} to 1M tokens in GLM 5.2~\cite{glm52}. However, this incurs a substantial memory footprint since the KV cache, which retains the states of previous tokens, can grow linearly with the context length. For example, in GLM-5.2~\cite{glm52}, serving 16 concurrent 1M-token sequences requires approximately 1.4~TB of BF16 KV storage. With 1.5~TB of BF16 model weights, total memory can reach about 2.9~TB, far exceeding the capacity of a single accelerator device. Consequently, inference providers may need to provision additional accelerators or host DRAM, increasing serving costs. For example, the 1.4-TB KV cache alone would cost about \$90/hour if provisioned in accelerator HBM, compared with roughly \$12.3/hour in DRAM and only \$0.12/hour on NVMe SSD \cite{aws_p4_instance,aws_ec2_pricing}.

A straightforward approach is to shrink the serving batch size. However, smaller batches reduce serving concurrency and accelerator utilization, directly lowering decoding throughput~\cite{agrawal2024taming,zhong2024distserve}. In our compute-only measurements, reducing the batch size from 32 to 8 lowers throughput from 540 to 140~tokens/s, a 74.1\% loss.

Alternatively, this motivates KV-cache offloading to the storage tier. SSDs provide sufficient capacity but can become a performance bottleneck. In conventional dense attention models, every decoding step accesses the KV states of the entire context. In the GLM-5.2 example above, one layer contains approximately 18.4~GB of KV data. Even assuming a read bandwidth of 28~GB/s with a next-gen PCIe~6.0 SSD~\cite{kioxia2026superhighiops}, transferring one layer takes approximately 658~ms. For an illustrative service-level objective (SLO) of 100~ms and 78 transformer layers, the average per-layer budget is approximately 1.28~ms. We optimistically allocate 1~ms to KV-cache retrieval, leaving the remainder for computation and synchronization. The 658-ms estimate assumes that all KV data for the layer is fetched from SSD. Even if only 20\% must be fetched\cite{zheng2026solidattention}, the estimated transfer time remains approximately 132~ms, far exceeding this I/O budget. Consequently, existing SSD-backed KV-cache systems primarily use SSDs for capacity-oriented KV storage and reuse rather than active dense decode-time access~\cite{qin2024mooncake,liu2025lmcacheefficientkvcache,gao2024cost,chen2025impress}.

Recent sparse-attention models~\cite{deepseekv32,glm52,lai2026minimaxsparseattention,gao2026mimosparse} alter the landscape. Under their \textit{full-store, sparse-read} access pattern, the full attention KV caches still needs to be stored, but each decoding step accesses only a small subset of them~\cite{deepseekv32,glm52,lai2026minimaxsparseattention}. In the GLM-5.2 example above with its Top-$K=2048$, each layer selects only $2048\times16\times1152\approx37.7$~MB of KV caches, compared with 18.4~GB under dense attention. Assuming that 20\% of the miss ratio in the HBM~\cite{zheng2026solidattention}, approximately 7.5~MB of KV caches need to be fetched from SSD per layer. Completing these reads within 1~ms requires approximately 7.5~GB/s, which is achievable in a PCIe~5.0 SSD with around 16 GB/s~\cite{huawei_oceandisk_300p}. SolidAttention~\cite{zheng2026solidattention} demonstrates this feasibility for memory-constrained PCs, achieving up to 3.1$\times$ speedup with a 128K-token context while reducing KV-cache memory usage by up to 98\%.
\section{Motivation}
\label{chap:motivation}

The success of SolidAttention (i.e., SSD-backed sparse-KV offloading on PCs~\cite{zheng2026solidattention}) raises a natural question: can the same approach scale to highly concurrent datacenter-scale (\textit{DC-scale}) serving? We answer this question in two steps: $(i)$ what storage I/O requirements does DC-scale sparse decoding impose (\S\ref{sec:motivation_gap})? and $(ii)$ can existing SSD-backed sparse KV offloading work satisfy these requirements in practice (\S\ref{sec:motivation_stack})?

\subsection{Estimation}
\label{sec:motivation_gap}

We first quantify the I/O requirements of decode-time KV offloading. We use an illustrative SLO budget of 100~ms~\cite{zhong2024distserve}. For GLM-5.2 with 78 transformer layers, this translates to an end-to-end budget of approximately $100/78\approx1.28$~ms per layer. We optimistically allocate 1~ms to KV-cache retrieval and leave the rest for computation and synchronization.

Under this 1-ms budget, consider batch size $B=16$, Top-$K=2048$~\cite{glm52}, 576 BF16 elements per token per layer, and an assumed 20\% miss ratio following SolidAttention~\cite{zheng2026solidattention} for selected KV entries in the upper-tier memory. Each layer must fetch approximately $2048\times16\times576\times2\times0.2\approx7.5$~MB from SSD, corresponding to approximately 7.5~GB/s of decode-time read bandwidth. More critically, the same layer generates $2048\times16\times0.2\approx6.5$K SSD accesses, which must be completed within 1~ms, requiring approximately 6.5~MIOPS. With more than 6K SSD accesses per layer, meeting the 1-ms retrieval window requires sub-millisecond P99.99 latency, since even a $0.01\%$ tail already corresponds to roughly one slow request per layer.

\begin{figure}[t]
    \centering
    \begin{subfigure}[t]{0.495\linewidth}
        \centering
        \includegraphics[width=\linewidth]{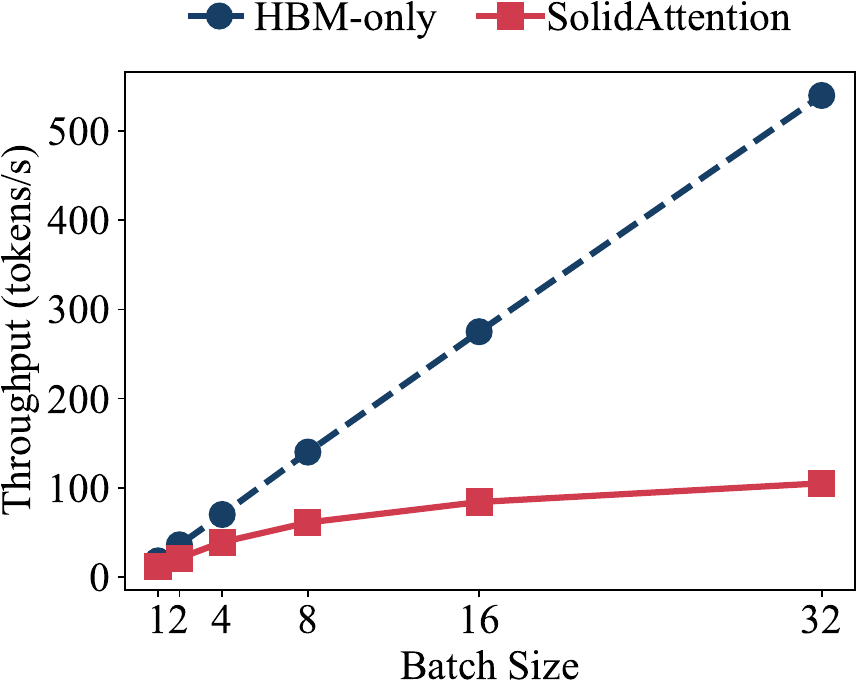}
        \caption{Throughput scaling of HBM-only and SSD offloading with batch size.}
        \label{fig:tps_batch}
    \end{subfigure}
    \hfill
    \begin{subfigure}[t]{0.495\linewidth}
        \centering
        \includegraphics[width=\linewidth]{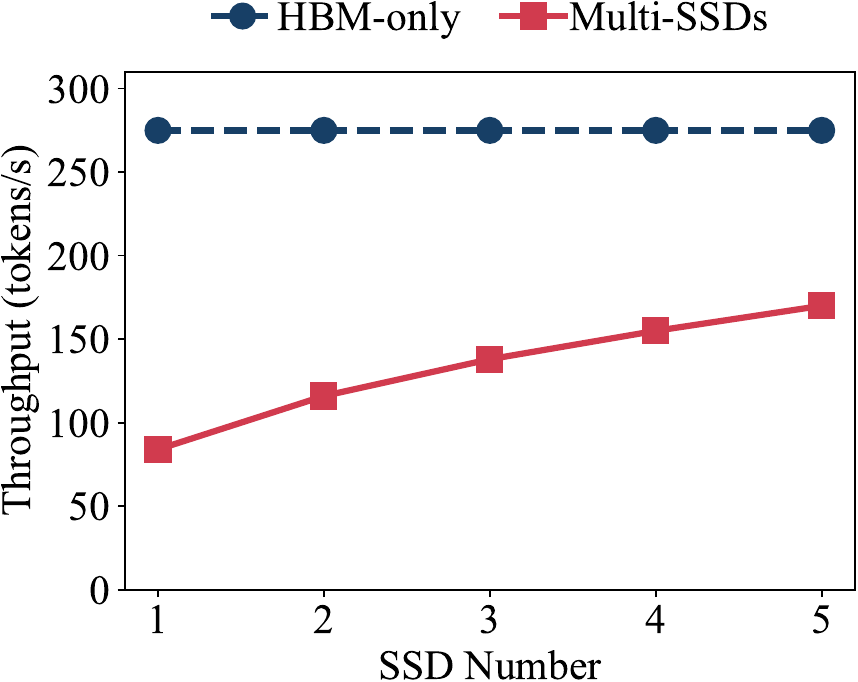}
        \caption{Throughput scaling of SSD offloading with the number of SSDs at batch size 16.}
        \label{fig:multi_ssd}
    \end{subfigure}
    \caption{Scaling limitations of commercial SSDs for DC-scale sparse KV serving. A single SSD saturates quickly as the serving batch size increases, while adding more SSDs provides limited benefits.}
    \label{fig:motivation_gap}
\end{figure}

\subsection{Validation}
\label{sec:motivation_stack}

Now, we evaluate whether existing work can satisfy these requirements. We use the same setup in \S~\ref{sec:eval_setup} with OceanDisk 300P PCIe 5.0 NVMe SSDs~\cite{huawei_oceandisk_300p}.

\paragraph{Existing work falls short at datacenter scale.}
We first evaluate the method of SolidAttention. Figure~\ref{fig:tps_batch} compares HBM-only execution with SSD-backed sparse KV serving as the serving batch increases. The performance gap widens rapidly with batch size and reaches 80.6\% at a batch size of 32, indicating that a single commercial SSD cannot sustain the increasingly bursty sparse-KV workload. This result is expected. Recent flagship PCIe~5.0 commercial SSDs~\cite{micron9550,solidigm_ps1010,huawei_oceandisk_300p} provide around 3~MIOPS, well below the 6.5~MIOPS requirement. More importantly, each attention layer waits for a set of more than 6K KV accesses to complete before proceeding. We measure a P99.99 I/O latency of 2.07~ms, exceeding the sub-millisecond requirement and making the completion time of the entire KV set vulnerable to even a small fraction of stragglers. In contrast, device bandwidth is sufficient, reaching up to 14~GB/s (requiring only 7.5~GB/s). Therefore, DC-scale sparse KV serving is constrained primarily by the need to sustain multi-million-IOPS KV accesses with low tail latency rather than bandwidth.

\paragraph{Scaling out with multiple SSDs provides limited improvement.}
A simple fix is to scale out with multiple SSDs and distribute KV requests across devices. We therefore stripe the KV cache across up to five SSDs. As shown in Figure~\ref{fig:multi_ssd}, increasing the number of SSDs improves throughput from only 84 to 170~TPS. Even with more than $2\times$ the aggregate IOPS required by the workload, the system reaches only 62\% of HBM-only throughput. Thus, simply provisioning sufficient aggregate SSD capability does not translate into proportional serving performance.

\begin{figure}[t]
    \centering
    \includegraphics[width=\linewidth]{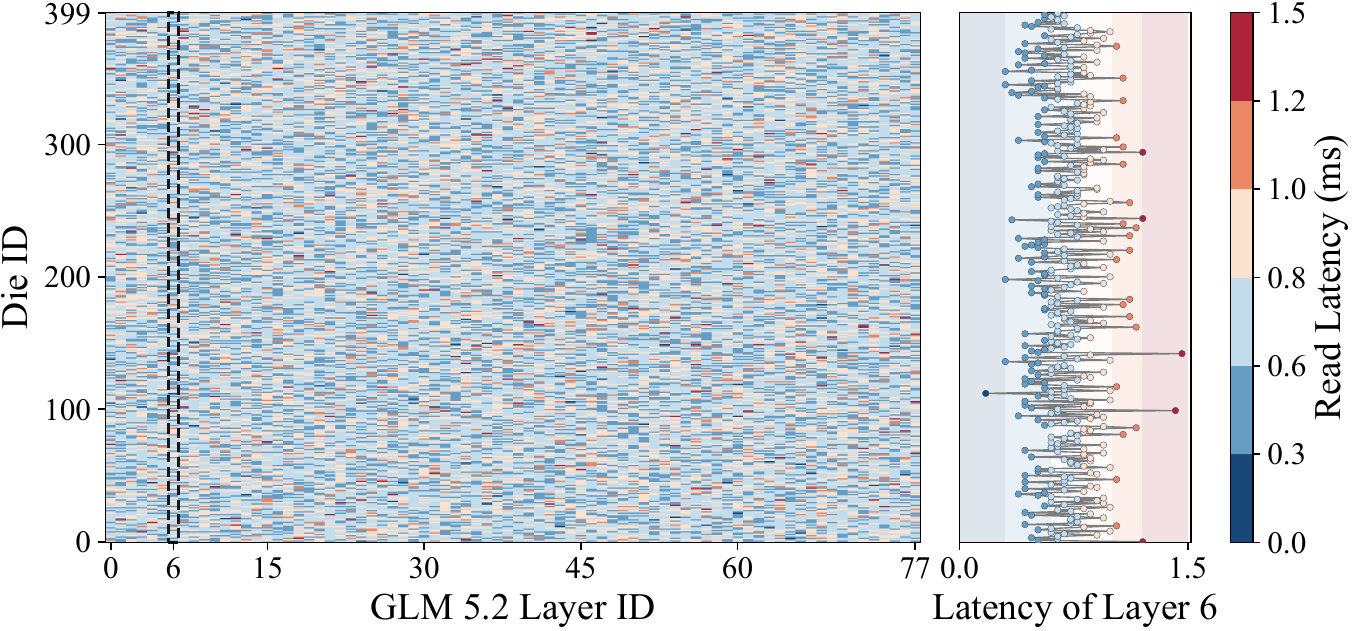}
    \caption{Die-level read-latency variation across GLM-5.2 layers under sparse KV accesses.}
    \label{fig:die_contention}
    \vspace{5pt}
\end{figure}

\begin{figure}[t]
    \centering
    \includegraphics[width=\linewidth]{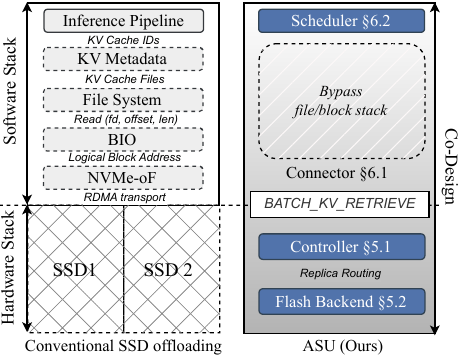}
    \caption{Comparison of the storage stacks used by conventional SSD-backed sparse KV offloading and \sysname. }
    \label{fig:compare}
    \vspace{5pt}
\end{figure}

\paragraph{Scale-out cannot avoid intra-SSD contention.}
To identify the limitation beyond aggregate IOPS, we further examine the latency of individual I/O requests in the above measurement. We find that the P99.99 I/O latency reaches around 1.48~ms, beyond the generous 1-ms retrieval window, even when aggregate IOPS becomes sufficient. Such tail latency may stem from contention inside each SSD. Requests assigned to the same device can still contend for shared flash channels, chips, and dies, creating stragglers that prevent the device from simultaneously sustaining high IOPS and stable low latency for DC-scale sparse decoding.

We further use FEMU~\cite{li2018case} to expose die-level execution information and profile sparse KV accesses across GLM-5.2 layers. Flash-level contention mainly comes from two sources: read-read contention when selected KV accesses concentrate on the same flash resources, and read-write/read-erase contention when retrieval overlaps with background KV persistence or flash operations~\cite{contention1,contention2}. Figure~\ref{fig:die_contention} shows substantial latency variation across dies and layers, confirming that scaling out with additional SSDs does not guarantee balanced service within each SSD. Such contention creates slow requests that extend the completion time of the entire KV access set, and can be further aggravated by the uneven access distribution commonly observed in sparse-attention workloads~\cite{zhang2025pqcache,wang2026predict,wang2026swarm}. Conventional block interfaces provide little control over this device-internal contention from the serving layer. In our experiments, striping KV data across up to five SSDs improves throughput but still fails to meet the 1-ms retrieval window. Consequently, each decoding step waits for the slowest of more than 6K KV accesses, which explains the throughput drop in Figure~\ref{fig:tps_batch}.

\needspace{5\baselineskip}
\subsection{Expectations}
\label{sec:motivation_assd}

The above results reveal two fundamental limitations: $(i)$ existing work on a single SSD lacks the IOPS capability and tail-latency control required by decode-time KV accesses; and $(ii)$ simply adding SSDs provides sub-linear throughput gains and leaves substantial tail latency unresolved.

These limitations motivate hardware-software co-design. The serving runtime identifies which KV entries must be retrieved together, while the SSD controls request processing and flash-resource scheduling. Figure~\ref{fig:compare} shows conventional block interfaces limit coordination between these two layers.

This drives us to break the conventional device boundary and revisit sparse KV serving from the SSD upward. We envision redesigning the device around sparse KV-cache accesses, and customizing the software stack to work collaboratively.
\section{Our Solution}
\label{chap:architecture}

\begin{figure}[t]
\centering
\includegraphics[width=0.95\linewidth]{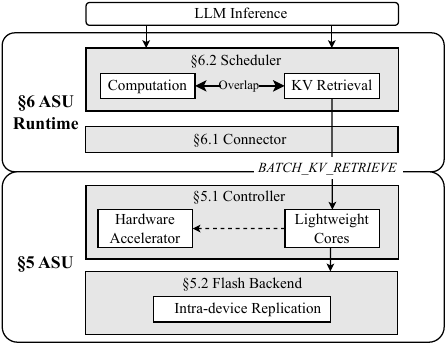}
\caption{Architecture of \sysname and \sysname Runtime.}
\label{fig:asu_arch}
\end{figure}

The observations in \S~\ref{chap:motivation} motivate us to redesign the storage stack for sparse decoding. We therefore build \sysname, an \textbf{A}I \textbf{S}torage \textbf{U}nit co-designed with \sysname Runtime for DC-scale sparse KV serving. As shown in Figure~\ref{fig:asu_arch}, the upper half presents \sysname Runtime, which consists of a connector and a scheduler, while the lower half presents \sysname, consisting of a controller and a flash backend. The runtime directly submits KV requests to the device and overlaps residual storage latency with decode-time computation, while the hardware provides the ability to process multi-million-IOPS KV requests per second and the intra-SSD latency control.

\sysname includes a controller and a flash backend. First, in the front end (i.e., controller), to sustain the million-level IOPS generated by sparse decoding, \sysname uses a wide, pipelined datapath with multiple lightweight programmable cores (LPCs) to handle simple per-request operations. We further employ dedicated ASIC accelerators to handle more compute-intensive operations, such as hashing and address translation, enabling high-throughput request processing. In the backend (i.e., flash), \sysname replicates decode-time KV data across disjoint flash groups and coordinates program/erase operations so that one group remains available for reads. The controller routes reads according to the current flash state and load to mitigate contention-induced tail latency.

\sysname Runtime includes a connector and a scheduler. The connector preserves KV identifiers across the serving and storage stack and submits KV requests directly to \sysname, bypassing conventional host-side file/block lookup and address translation. The device controller resolves these identifiers to storage locations. Multiple token-level KV requests can further be packed into a single batched command, reducing host-device command submission overhead. The scheduler reduces the storage latency exposed on the critical path by splitting the serving batch into two micro-batches and staggering KV-cache retrieval with independent computation across layers, extending the overlap window beyond a single operator.

\subsection{Workflow}
\label{sec:architecture_access}

Figure~\ref{fig:asu_arch} shows the end-to-end sparse KV retrieval path in \sysname. \ding{172}\ \textbf{Schedule computation and KV retrieval.} The scheduler splits the serving batch into two micro-batches and staggers their execution across layers, allowing KV retrieval of one micro-batch to overlap with independent computation from the other. \ding{173}\ \textbf{Generate and submit KV requests.} The sparse-attention indexer selects Top-$K$ tokens. KV entries resident in upper-tier memory are served locally. The connector maps only the missing entries to KV identifiers and offsets, then packs up to 64 retrieval requests into one \texttt{BATCH\_KV\_RETRIEVE} command and submits it to \sysname. \ding{174}\ \textbf{Process KV requests in the controller.} The controller decomposes the batched command into individual KV requests and resolves their KV identifiers to logical addresses. \ding{175}\ \textbf{Select and access flash replicas.} Using flash-state and load information, the controller selects a replica, reads the requested KV data from the corresponding flash, and transfers the data to the specified destination buffer. The runtime schedules the dependent attention computation once the required KV reads for that layer and micro-batch have completed.
\section{\sysname Design}
\label{chap:device}

\subsection{Controller}
\label{sec:kv_controller}

\paragraph{Design goals.}
Sparse decoding at DC scale can generate multiple millions of KV-cache reads per decoding window. Such a rate of requests places two demands on the controller. $(i)$ the controller must sustain multi-million-IOPS KV request processing rates without becoming the throughput bottleneck; $(ii)$ it must expose sufficient parallelism to absorb thousands of concurrent KV requests while keeping controller-induced queueing latency within the sub-millisecond retrieval window.

Conventional cores are not a good fit for this workload. Their out-of-order execution, deep cache hierarchies, and coherence logic provide little benefit for simple, fixed-format request processing, while their power costs limit the degree of parallelism that can be provisioned within the controller.

\paragraph{Execution architecture.}
To meet these requirements, we employ around 100 lightweight programmable cores (LPCs) running at approximately 1~GHz. Each LPC uses a short in-order pipeline and local SRAM instead of conventional caches, keeping the core compact while enabling deterministic sub-microsecond request processing. Programmability allows request-processing logic to evolve with KV formats and host protocols through firmware updates.

The LPCs are organized hierarchically to expose request-level parallelism. Each LPC hosts 1--8 lightweight execution contexts, called Execution Units (EUs), which share the LPC's execution pipeline and local SRAM while maintaining independent firmware task state. One LPC forms a Cluster Unit (CU), which serves as the scheduling container for its EUs. Multiple CUs assigned to the same task are further grouped into a CU Group (CUG), enabling coordinated scheduling and work redistribution across LPCs. \sysname supports up to 32 CUGs, with one or more CUGs assigned to each task type according to its processing demand.

\begin{figure}[t]
\centering
\includegraphics[width=\linewidth]{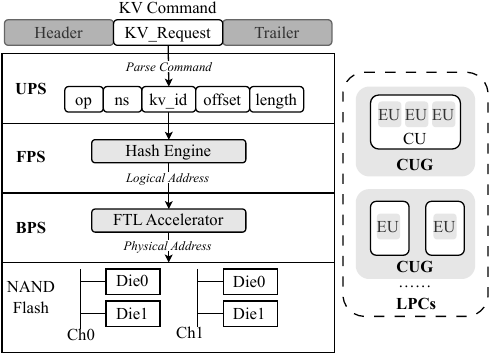}
\caption{Overview of the \sysname controller.}
\label{fig:controller}
\end{figure}

\paragraph{Request-processing pipeline.}
We map the KV request-processing path onto this execution hierarchy by assigning CUGs to three classes of tasks, forming the UPS, FPS, and BPS pipeline shown in Figure~\ref{fig:controller}:
\begin{itemize}[nosep,leftmargin=11pt]
\item \textit{Unified Protocol Stage (UPS).} The UPS directly interacts with the host. It receives host RPCs and parses their command fields and parameters. For batched KV commands (see details in \S\ref{sec:kv_request_management}), it decomposes the batch into individual KV requests. Each request is then forwarded to the FPS for address resolution.
\item \textit{Front-end Processing Stage (FPS).} The FPS derives the logical address from the namespace and KV identifier, then partitions the request according to the FTL access granularity using 4, 8, or 16~KB slices and forwards the resulting requests to the backend.
\item \textit{Backend Processing Stage (BPS).} The BPS resolves each logical address to its physical address through hardware-accelerated FTL. It dispatches accesses to the corresponding NAND dies and selects a replica according to the current per-die contention state (see details in \S~\ref{sec:kv_replica_latency_control}).
\end{itemize}
Requests traverse these stages sequentially, while different requests are processed concurrently across stages and CUGs.

A queueing fabric decouples the three stages and absorbs bursty KV arrivals. Eight host-facing submission queues buffer incoming requests, while hundreds of internal queues distribute requests across the processing cores. The BPS further maintains one queue per NAND channel to expose flash-level parallelism.

\paragraph{Implementation.}
Each pipeline stage is implemented as a task program executed by one or more CUGs. Because all LPCs share the same programmable organization, \sysname can repartition CUs among CUGs in firmware as the load across UPS, FPS, and BPS changes.

Compute-intensive operations, such as hashing, are offloaded to non-blocking ASIC accelerators; an EU issues an operation and continues executing other ready work. In particular, the FPS derives each logical address from the namespace and KV identifier through a single hardware hash operation (approximately 120~ns), eliminating an explicit KV-to-LBA mapping table and its associated DRAM footprint.

CUG-level scheduling redistributes work among CUs assigned to the same task type, preventing bursty arrivals from stranding available EUs. Queue management provides backpressure only when downstream capacity is exhausted, while per-channel BPS queues allow flash accesses to be issued independently across NAND channels.

\subsection{Flash Backend}
\label{sec:kv_replica_latency_control}

\paragraph{Design goals.}
High request-processing throughput alone does not guarantee low completion latency. When a flash die is serving a write or erase operation, concurrent reads to the same die can suffer from read-write and read-erase conflicts, which substantially increase tail latency. Sparse attention waits for all selected KV-cache reads to complete before proceeding, so even a small number of conflicted accesses can extend the completion time of the entire retrieval set. The flash backend therefore needs an alternative read path that allows requests to avoid dies under write or erase pressure.

\paragraph{Intra-device replication.}
Replication provides multiple read paths and is a well-established technique for mitigating storage hotspots and improving latency predictability~\cite{skourtis2014flash,qin2024mooncake}. However, placing replicas across multiple SSDs requires the host runtime to track the placement and select a target, reintroducing the host-side overhead shown in Figure~\ref{fig:compare}. Likewise, NVMe Predictable Latency Mode (PLM)~\cite{nvme_plm} relies on the host to manage read windows for predictable latency. \sysname instead maintains both copies within the same SSD and selects replicas inside the device, directly using device-internal flash state without any host-side scheduling.

We use the power-of-$d$-choices principle~\cite{azar1999balanced} to estimate the benefit of providing multiple candidate read paths. As shown in Table~\ref{tab:replica_tail}, dual replication reduces the P99.99 maximum die load from 32 to 15 requests per die, a 53.1\% reduction. Increasing the replication factor to three or four provides only marginal additional improvement while proportionally increasing write amplification and flash capacity overhead. We therefore adopt two copies as the default design point.

\paragraph{Replica placement.}
\sysname partitions the flash resources into two disjoint groups along a NAND-flash parallel unit, such as channel or die, giving a primary group and a replica group. The two KV copies are mapped to different groups, ensuring that they do not share the same selected parallel unit.

Writes to the two groups are serialized so that only one group performs program or erase operations at a time. The other group therefore remains free of write and erase activity and can continue serving reads. This design sacrifices write parallelism and reduces the available write bandwidth. However, decode-time KV traffic is read-dominated and generates substantially less write traffic, making this trade-off acceptable for reducing read-tail latency.

\begin{table}[t]
\centering
\small
\begin{tabular}{lcccc}
\toprule
Replica. & Mean Max. & P99 & P99.99 & P99.99 Reduction \\
\midrule
1$\times$ & 23.43 & 28 & 32 & -- \\
2$\times$ & 13.97 & 14 & 15 & 53.1\% \\
3$\times$ & 13.02 & 14 & 14 & 56.3\% \\
4$\times$ & 13.00 & 13 & 13 & 59.4\% \\
\bottomrule
\end{tabular}
\caption{Effect of replication factor on the tail latency. Mean Max. denotes the average maximum per-die request count.}
\label{tab:replica_tail}
\end{table}

\begin{figure}[t]
\centering
\includegraphics[width=\linewidth]{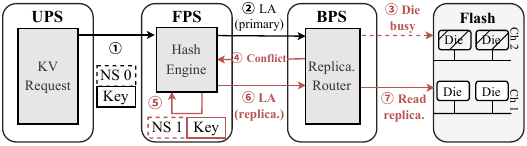}
\caption{Overview of conflict-driven rerouting.}
\label{fig:replica}
\end{figure}

\paragraph{Contention-aware routing.}
Figure~\ref{fig:replica} shows the conflict-driven replica rerouting path. The UPS first forwards the KV request to the FPS, where the hash engine derives the logical address of the primary copy from its KV identifier. The BPS then checks whether the target flash resource is currently involved in a write or erase operation.

If the primary copy is subject to a read-write or read-erase conflict, the BPS returns a conflict indication to the FPS instead of waiting for the conflicting flash operation to complete. The FPS then derives the logical address of the replica and resubmits the request to the BPS. Because the two copies reside in two groups and writes are active in only one group at a time, the replica provides an alternative path that avoids the current write or erase conflict.

When the primary copy is free of write or erase conflicts, the FPS also derives the replica's logical address, allowing the BPS to resolve its physical location and check its contention state. The controller excludes any copy subject to a write or erase conflict. If only one copy is conflict-free, it serves the read. If both copies are conflict-free, \sysname selects the less-loaded candidate using hardware-maintained counters of outstanding requests at the die, chip, and channel levels:

\begin{equation}
F = \alpha N_{\mathrm{die}} + \beta N_{\mathrm{chip}} + \gamma N_{\mathrm{channel}},
\end{equation}
where $N_{\mathrm{die}}$, $N_{\mathrm{chip}}$, and $N_{\mathrm{channel}}$ denote the current outstanding accesses at the corresponding flash hierarchy levels. The request is dispatched to the candidate with the lower score. This allows \sysname to use fixed replica placement while selecting the less-contended copy online, avoiding write- and erase-induced contention without host-side routing.

\paragraph{Implementation.}
We implement \sysname to expose one host-visible namespace for replicated KV data and reserve another internal namespace for the secondary copy. The host issues each write only once, while the UPS duplicates it internally and rewrites the namespace of the second request to the internal namespace. The namespace serves both to distinguish the two copies and to drive their deterministic placement. Requests under the host-visible namespace are mapped to the primary group, and those under the reserved namespace to the replica group.

The FPS keeps a small SRAM state record of which flash group is currently in the write phase. This state coordinates the alternating write schedule with the BPS and determines which replica group remains available for reads. Write data is first buffered in power-loss-protected DRAM, allowing completion to be returned before flash programming finishes while preserving acknowledged data across power failures. Failed program operations are handled by the device's retry and media-error recovery mechanisms.

The BPS reports write/erase conflicts to the FPS through a dedicated conflict status. The FPS uses this indication to derive the replica address under the reserved namespace and resubmit the request. Hardware counters track outstanding requests at the die, chip, and channel levels and are updated on each flash dispatch and completion. These counters provide load information used by the contention-aware routing policy.

\subsection{Prototype}
\begin{figure}[t]
\centering
\includegraphics[width=0.93\linewidth]{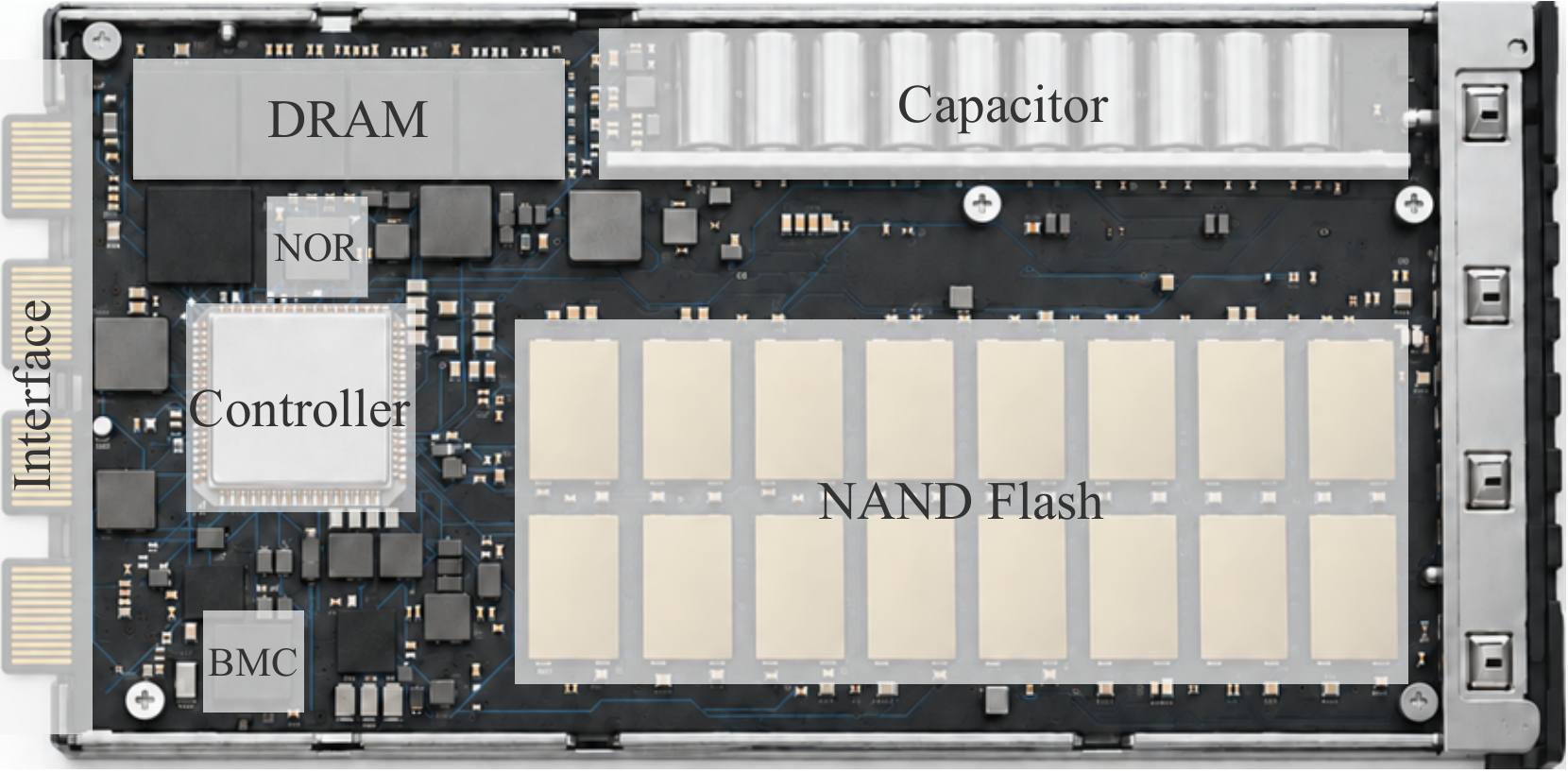}
\caption{Real-device prototype of \sysname.}
\label{fig:asu_demo}
\end{figure}

Figure~\ref{fig:asu_demo} shows the real-device prototype of \sysname. The prototype integrates the controller, on-board DRAM, NAND flash, and supporting components into a complete storage device. The figure is a simplified architectural overview intended to show the implemented system. Certain details are abstracted due to confidentiality constraints.

\section{\sysname Runtime}
\label{chap:runtime}

\subsection{Connector}
\label{sec:kv_request_management}

\paragraph{Design goals.}
Sparse decoding generates fine-grained KV retrieval requests after Top-$K$ selection, whereas conventional SSDs expose a block interface, as shown in Figure~\ref{fig:compare}. GeminiFS~\cite{qiu2025geminifs} and Tutti~\cite{qiu2026tuttimakingssdbackedkv} provide file and KV object abstractions, respectively. However, software-based approaches face two challenges: $(i)$ CPU-side address resolution after Top-$K$ selection incurs additional synchronization~\cite{qureshi2023bam}, while accelerator-side resolution consumes compute (e.g., GPU hash lookups are up to $50\times$ slower than on the CPU~\cite{qiu2026tuttimakingssdbackedkv}). $(ii)$ Mapping metadata consumes substantial memory capacity, with a fully cached GeminiFS-style block map for \sysname requiring approximately 125~GB of memory~\cite{qiu2025geminifs}.

To simplify the I/O stack, \sysname offloads KV address resolution and block-level request generation to \sysname controller described in \S\ref{sec:kv_controller}. The controller natively accepts KV requests and derives logical addresses through its hardware hash engine, eliminating the need for explicit KV-to-LBA mapping tables. This allows the connector to submit KV requests directly from the accelerator to the SSD without host CPU involvement or accelerator-side KV-to-LBA translation.

\paragraph{KV request construction.}
Modern LLM serving systems such as vLLM~\cite{vllmascend} organize the KV cache into fixed-size pages~\cite{kwon2023pageattention} (e.g., 64 tokens per page). After Top-$K$ selection, each selected token-level KV-cache entry can therefore be represented by its KV-page identity and its offset within that page. We assign each KV page a \texttt{KV\_ID} composed of its request, transformer layer, and logical page identities, i.e., $\langle\textit{request\_id},\textit{layer\_id},\textit{page\_id}\rangle$. A selected KV entry is then identified by $\langle\texttt{KV\_ID},\texttt{offset},\texttt{length}\rangle$, where \texttt{offset} specifies the byte offset within the KV page and \texttt{length} specifies the number of contiguous bytes to retrieve. 

The connector preserves these KV identifiers from the serving framework to \sysname. The inference framework accesses offloaded KV cache through \texttt{kv\_get} and \texttt{kv\_put}, which submit the KV identifier, intra-page offset, and length directly to the device. The controller then resolves each identifier to its storage location as described in \S\ref{sec:kv_controller}.

\paragraph{Batched KV request submission.}
While the KV-native interface eliminates software KV-to-LBA translation, submitting each KV request individually still incurs per-command overhead. The token-level KV entries selected by sparse attention are physically scattered across flash and therefore generally cannot be efficiently coalesced into large sequential reads. They can, however, share a single device command. As shown in Listing~\ref{lst:br_desc}, the connector packs up to 64 KV requests into one \texttt{BATCH\_KV\_RETRIEVE} command, with each entry carrying a KV identifier, an intra-page offset, a length, and a destination address. \texttt{BATCH\_KV\_STORE} similarly batches background store requests. Once the command reaches \sysname, the UPS expands it into independent KV requests, amortizing command submission overhead while preserving intra-SSD parallelism.

\begin{lstlisting}[float=t,linewidth=0.97\linewidth,caption={BATCH\_KV\_RETRIEVE command descriptor.},label={lst:br_desc}]
struct batch_retrieve_desc {
  uint32_t num_entries;
  uint32_t flags;
  struct io_entry {
    uint64_t kv_id;  // KV-page identifier
    uint64_t offset; // intra-page offset
    uint64_t length; // length to retrieve
    uint64_t buf;    // destination address
  } entries[MAX_BATCH]; // default: 64
};
\end{lstlisting}

\begin{figure}[t]
\centering
\includegraphics[width=\linewidth]{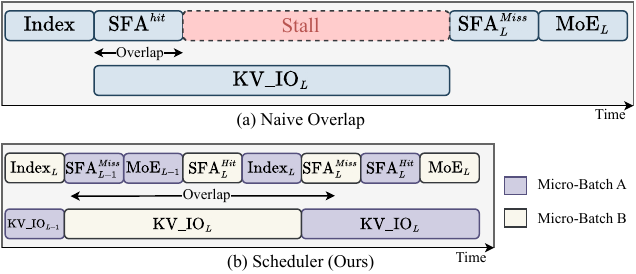}
\caption{Overview of dual micro-batch pipelining.}
\label{fig:dmp}
\end{figure}

\subsection{Scheduler}
\label{sec:dual_pipeline}

\paragraph{Design goals.}
Prior systems hide KV-retrieval latency through fine-grained computation--I/O overlap. For example, ECHO pipelines KV-cache I/O with indexer computation~\cite{echo}, while SolidAttention overlaps missing-block loading with KV projection~\cite{zheng2026solidattention}. In our case, storage latency can exceed the computation window exposed by a single operator. We therefore need a larger overlap window to hide residual storage latency without violating attention dependencies.

\paragraph{Micro-batching with cross-layer scheduling.}
As shown in Figure~\ref{fig:dmp}, the naive scheme decomposes sparse attention into $\text{Index}$, $\text{SFA}^{Hit}$, and $\text{SFA}^{Miss}$, followed by $\text{MoE}$. After $\text{Index}$ identifies the required KV cache and launches $\text{KV\_IO}$ asynchronously, $\text{SFA}^{Hit}$ computes over the locally available KV cache while retrieval is in flight, and $\text{SFA}^{Miss}$ then consumes the retrieved entries; the two partial outputs are merged using their softmax normalization statistics before $\text{MoE}$. The naive scheme can therefore overlap $\text{KV\_IO}$ only with the $\text{SFA}^{Hit}$ window, so any retrieval that outlasts this window stalls the computation.

To extend this window, \sysname uses dual micro-batch pipelining (DMP), which splits each serving batch into two micro-batches, $A$ and $B$, and staggers their execution across successive layers, so that the KV retrieval of one micro-batch overlaps with dependency-ready computation from the other. After micro-batch $B$ completes $\text{Index}_L$ and submits $\text{KV\_IO}_L(B)$, micro-batch $A$ continues its remaining computation in layer $L-1$, then executes $\text{Index}_L$ and $\text{SFA}^{Hit}_L$ while issuing its own $\text{KV\_IO}_L(A)$. Once $B$'s retrieval completes, $B$ proceeds with $\text{SFA}^{Miss}_L$ and $\text{MoE}_L$, and the two micro-batches alternate these roles across layers. This cross-layer pipeline exposes a longer overlap window than the naive scheme, hiding more residual NAND latency and reducing decode-time stalls.

\paragraph{Implementation.}
We implement DMP in vLLM-Ascend~\cite{vllmascend} without modifying upstream vLLM code. An out-of-tree $\text{SFA}$ implementation separates $\text{Index}$ from attention execution, while a model-level forward patch exposes separate $\text{Index}$, $\text{SFA}$, and $\text{MoE}$ paths for cross-layer scheduling. A tagged asynchronous loader tracks $\text{KV\_IO}$ requests by layer and micro-batch, while stream events enforce KV-readiness before $\text{SFA}^{Miss}$ and the dependency from $\text{MoE}_L(A)$ to $\text{Index}_{L+1}(A)$ without global accelerator synchronization. To avoid introducing another storage dependency, \sysname keeps the compact indexer key cache resident in HBM and offloads only the larger attention KV cache.

We further preserve fixed execution shapes for ACL Graph replay~\cite{vllmascend_aclgraph}. The serving batch is split evenly at request boundaries, and the smaller micro-batch is padded to ensure equal micro-batch sizes. Per-micro-batch execution contexts maintain the corresponding attention metadata and padding masks, while dummy tokens are excluded from KV writes and miss classification and contribute no attention output. This allows the staggered schedule to reuse a stable graph structure while preserving each micro-batch's data dependencies.
\section{Evaluation}
\label{sec:evaluation}

\subsection{Experimental Setup}
\label{sec:eval_setup}

\paragraph{Hardware.}
We conduct experiments on a server with 8 Ascend 950DT NPUs (144~GB of HBM each~\cite{huawei2025ascend950dt}) and 512~GB of DDR5 host memory. We use 4 NPUs for prefill and 4 NPUs for decode on vLLM-Ascend 0.18~\cite{vllmascend}, with 2-way pipeline parallelism and 2-way tensor parallelism for decoding. For storage, we use a 64~TB \sysname prototype, of which 7.68~TB of usable capacity serves active decoding KV caches and the rest holds prefill caches for prefix reuse.

\paragraph{Baselines.} We compare \sysname against three baselines: $(i)$ \textit{HBM-only}, which keeps the KV cache entirely in HBM without offloading; $(ii)$ \textit{DRAM offloading}, which offloads decode-time KV cache to host DRAM following the setup of ECHO~\cite{echo}; and $(iii)$ \textit{SSD offloading}, which follows a SolidAttention-style decode-time KV offloading design~\cite{zheng2026solidattention}. For SSD offloading, we use an OceanDisk 300P PCIe 5.0 NVMe SSD~\cite{huawei_oceandisk_300p} with an SPDK-based block interface and the naive overlap scheme in \S\ref{sec:dual_pipeline}.

\paragraph{Workloads.} We evaluate \sysname on GLM-5.2~\cite{glm52} and DeepSeek V3.2~\cite{deepseekv32}, using LongBench~\cite{bai2024longbenchbilingualmultitaskbenchmark} workloads under W4A8 quantization. We construct contexts by concatenating tokens from LongBench to the target length for decoding. For DeepSeek V3.2, we extend its context-length limit to enable 1M-token measurements, without claiming model quality. 

\subsection{Micro-benchmark of \sysname}
\label{sec:microbench}

\begin{figure}[!t]
\centering
\includegraphics[width=\linewidth]{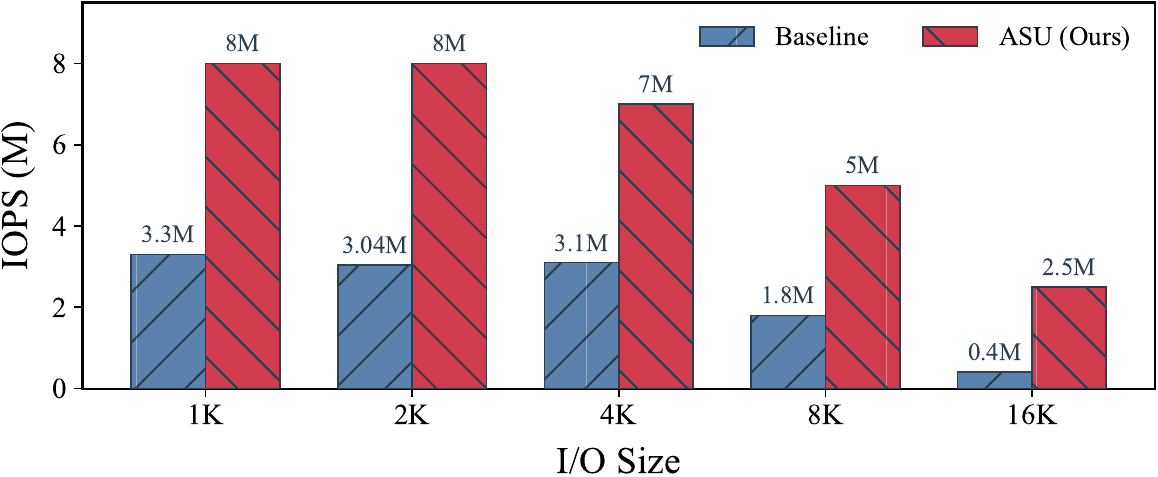}
\caption{Random-read IOPS across different I/O sizes.}
\label{fig:iops_vs_io_size}
\vspace{10pt}
\centering
\includegraphics[width=\linewidth]{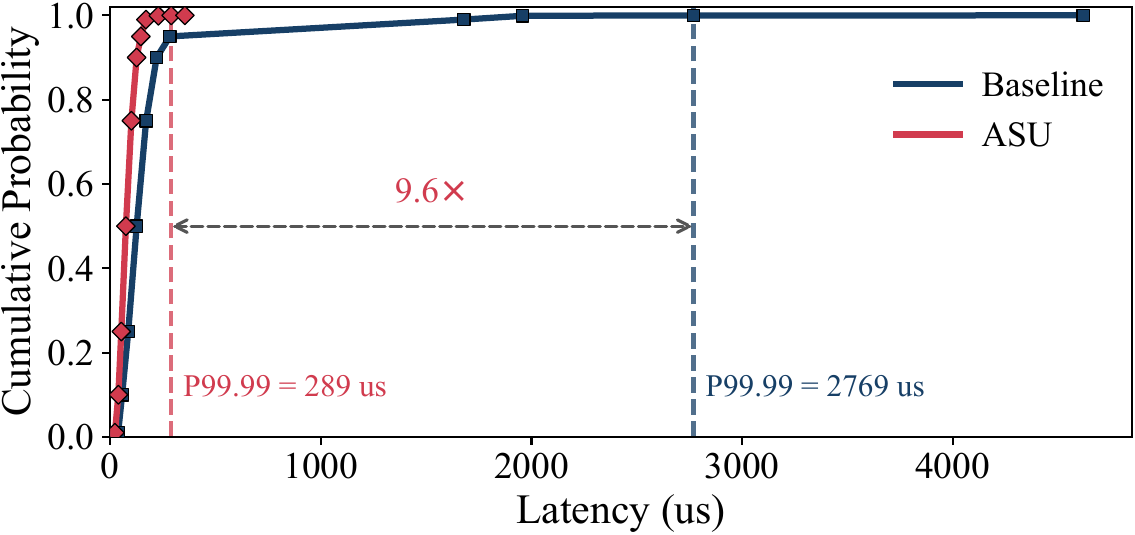}
\caption{Read tail latency under concurrent random reads and 3~GB/s background writes.}
\label{fig:tail_latency}
\vspace{10pt}
{\small\centering
\small
\begin{tabular}{lcc}
\toprule
Bandwidth & Commercial SSD & \sysname \\
\midrule
Read  & 14.8~GB/s & 41.2~GB/s \\
Write w/o replication & 11.0~GB/s & 40.3~GB/s      \\
Write w/ replication & -- & 19.8~GB/s      \\
\bottomrule
\end{tabular}
\captionof{table}{Sequential read and write bandwidth.}
\label{tab:bandwidth}}
\end{figure}

\begin{figure*}[t]
\centering
\includegraphics[width=0.98\textwidth]{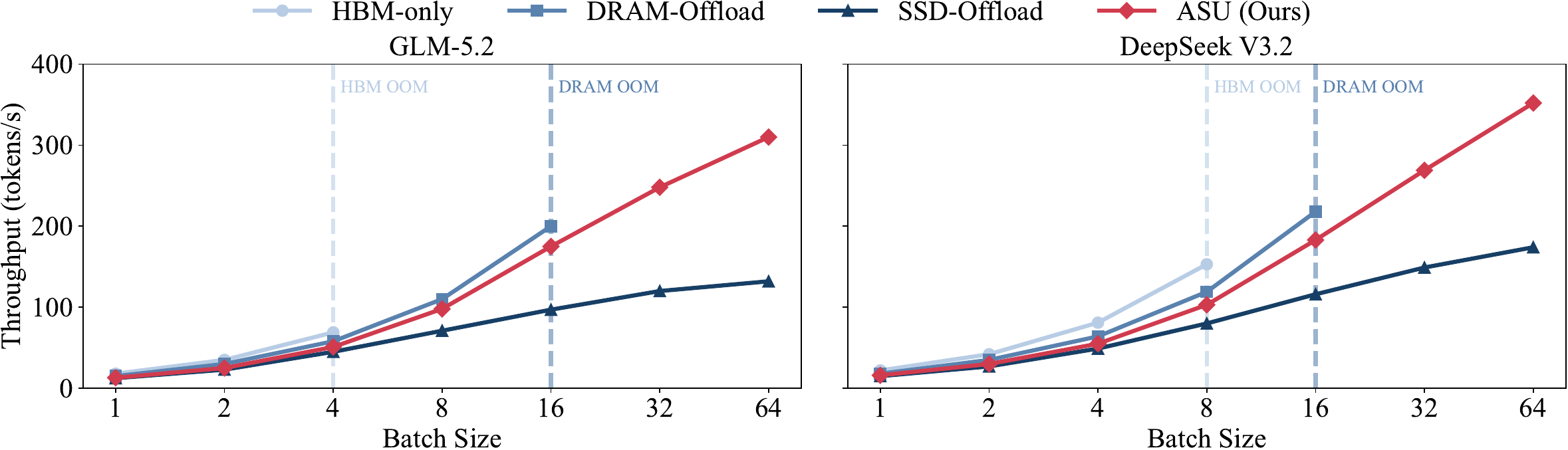}
\caption{End-to-end throughput as batch size increases under 256K context length.}
\label{fig:exp1_tps_vs_bs}
\end{figure*}

\begin{figure*}[t]
\centering
\includegraphics[width=0.98\textwidth]{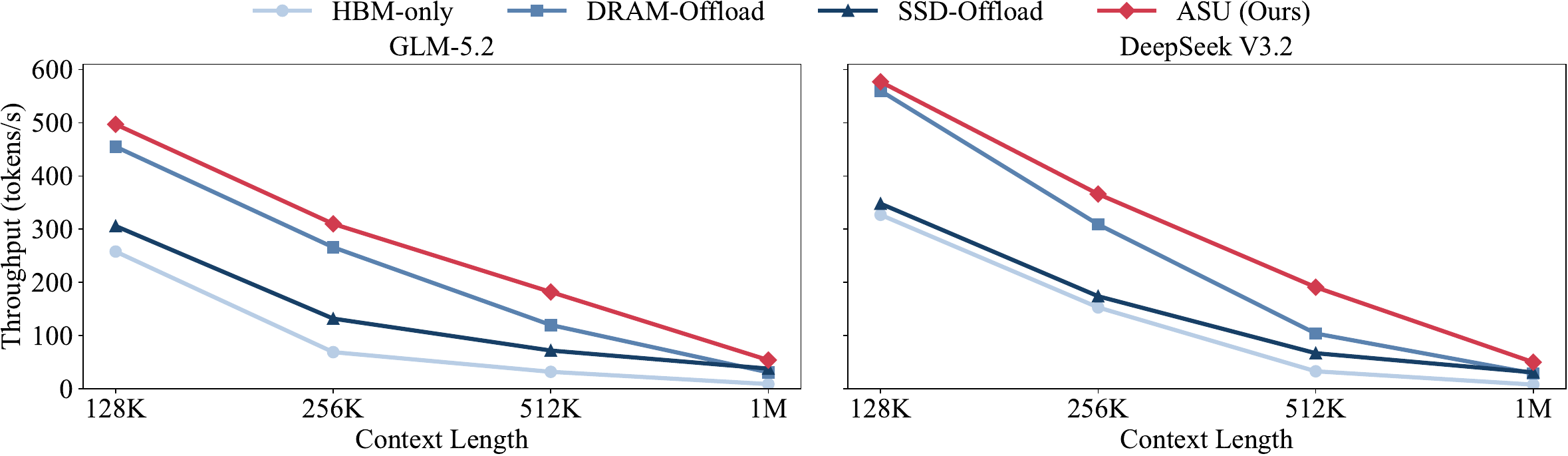}
\caption{Maximum end-to-end throughput as context length increases under maximum supported batch size.}
\label{fig:exp1_tps_vs_sq}
\end{figure*}

In this section, we use fio~\cite{fio} to evaluate the random-read IOPS, tail latency, and sequential write/read bandwidth of \sysname and compare it with a PCIe~5.0 commercial SSD~\cite{huawei_oceandisk_300p}.

\paragraph{IOPS.}
We first evaluate random-read IOPS across I/O sizes from 1~KiB to 16~KiB. As shown in Figure~\ref{fig:iops_vs_io_size},  our \sysname prototype sustains approximately 8~MIOPS at 1-2~KiB and 7~MIOPS at 4~KiB, substantially exceeding the approximately 3.3~MIOPS random-read capability of high-end commercial SSDs~\cite{huawei_oceandisk_300p}. As the I/O size increases, the request rate gradually becomes bandwidth-bound: \sysname delivers approximately 5~MIOPS at 8~KiB and 2.5~MIOPS at 16~KiB. These values closely approach the bandwidth limit around 40~GB/s (detailed in the following experiment). This result shows that \sysname's controller can sustain multi-million-IOPS KV request processing before the bottleneck shifts from request processing to host-device bandwidth. This operating region matches sparse KV retrieval, which generates a large number of small, randomly located accesses rather than large sequential transfers. In particular, the 4~KiB configuration still sustains about 7~MIOPS, exceeding the 6.5~MIOPS requirement in \S~\ref{sec:motivation_gap}.

\paragraph{Tail latency.}
We measure read tail latency under random reads with a sustained 3~GB/s background write stream, emulating concurrent prefill KV writes. As shown in Figure~\ref{fig:tail_latency},  our \sysname prototype achieves an average read latency of 79~$\mu$s, with P99, P99.9, P99.99, P99.999, and P99.9999 latencies of 169, 228, 289, 354, and 502~$\mu$s, respectively. Intra-device replication and contention-aware routing (\S\ref{sec:kv_replica_latency_control}) mitigate flash-level contention, keeping even the P99.9999 read latency below the 1-ms retrieval budget derived in \S\ref{sec:motivation_gap}.

We further measure the per-layer KV-set completion latency at batch size 16. Under decoding-only workloads, the P95, P99, P99.9, P99.99, and maximum latencies are 144, 148, 154, 190, and 460~$\mu$s, respectively. With concurrent background writes, they increase to 194, 199, 208, 442, and 1,400~$\mu$s, respectively. Even under write contention, the P99.99 KV-set completion latency remains below the 1-ms retrieval budget.

\paragraph{Bandwidth.}
Table~\ref{tab:bandwidth} shows the sequential bandwidth measured on our \sysname prototype. It achieves 41.2~GB/s of sequential read bandwidth and 40.3~GB/s of sequential write bandwidth without replication, compared with 14.8~GB/s and 11.0~GB/s, respectively, on the commercial SSD baseline. Enabling replication halves the write bandwidth to 19.8~GB/s because each KV write is issued to both copies, but this still exceeds the write bandwidth of the high-end PCIe 5.0 SSD baseline. This trade-off is acceptable for sparse KV serving, where decode-time traffic is read-dominated and write traffic is limited. The higher bandwidth is enabled in part by the high-bandwidth UB interconnect~\cite{liao2025ub} used in our prototype.

\paragraph{NAND endurance.}
Decode-time traffic is read-dominated. Since the tokens generated during decoding are typically a small fraction of the context (e.g., 2K out of 128K), the KV cache written per request is small, and NAND endurance is not a limiting concern in our evaluation.

\subsection{End-to-End Throughput}
\label{sec:eval_e2e}

In this section, we evaluate the end-to-end \textit{decoding} throughput of our \sysname prototype with \sysname Runtime. Since \sysname targets decode-time throughput, prefill TTFT is not evaluated, and the background write stream in \S~\ref{sec:microbench} is not included.

\paragraph{Throughput scaling with batch size.}
We evaluate whether ASU can convert the capacity advantage of SSDs into higher end-to-end serving throughput as concurrency increases. We fix the context length at 256K tokens and sweep batch sizes in powers of two from 1 to 64 on GLM-5.2 and DeepSeek V3.2. We use the tokens per second (TPS) as the metric and compare \sysname against HBM-only serving, DRAM offloading, and SSD offloading described in \S~\ref{sec:eval_setup}.

Figure~\ref{fig:exp1_tps_vs_bs} shows that \sysname continues to increase throughput as concurrency grows. HBM-only and DRAM offloading are eventually limited by memory capacity, while commercial SSD offloading increasingly saturates under high request pressure. At batch size 64, \sysname achieves $2.35\times$ and $2.02\times$ the throughput of SSD offloading on GLM-5.2 and DeepSeek V3.2, respectively. Specifically:
\begin{itemize}[nosep,leftmargin=11pt]
\item \sysname trades modest per-request overhead for substantially higher serving concurrency. HBM-only and DRAM offloading remain faster while the KV cache fits in upper-tier memory, but their capacity limits restrict GLM-5.2 and DeepSeek V3.2 to batch sizes 4/8 and 16/16, respectively. At batch size 16, \sysname achieves 12.5\% and 16.1\% lower throughput than DRAM offloading on GLM-5.2 and DeepSeek V3.2, respectively, yet continues scaling to batch size 64. At that point, it achieves $1.55\times$ and $1.61\times$ the maximum throughput attainable with DRAM offloading. This shows that \sysname preserves much of the performance of upper-tier-memory offloading while removing its capacity-imposed throughput ceiling.
\item \sysname sustains throughput as SSD request pressure increases. Compared with commercial SSD offloading, \sysname's throughput advantage grows with batch size, from $1.80\times$ and $1.58\times$ at batch size 16 to $2.07\times$ and $1.81\times$ at batch size 32 and $2.35\times$ and $2.02\times$ at batch size 64 on GLM-5.2 and DeepSeek V3.2, respectively. As concurrency increases, more fine-grained KV requests are submitted simultaneously, causing commercial SSD offloading to saturate. In contrast, \sysname sustains the higher request rate through its high-throughput controller and flash backend, while the runtime scheduler overlaps residual KV retrieval with computation. These results show that \sysname converts SSD capacity into serving throughput more effectively under DC-scale.
\end{itemize}

\begin{figure}[t]
\centering
\includegraphics[width=\linewidth]{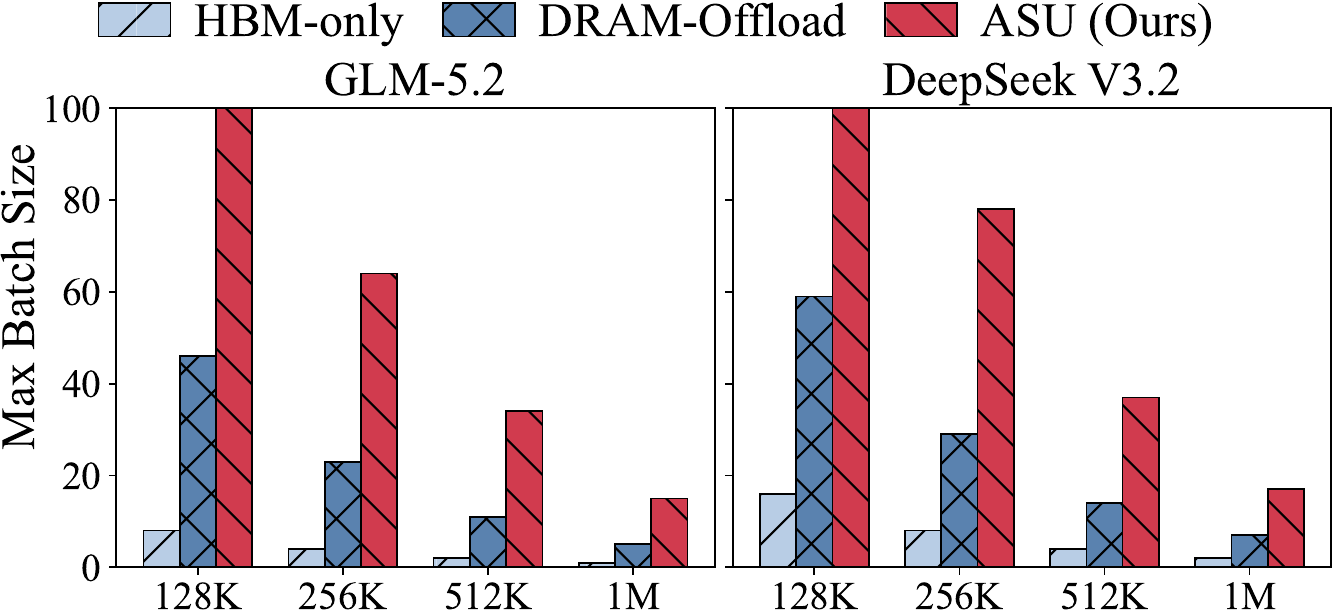}
\caption{Comparison of maximum supported batch size.}
\label{fig:support}
\end{figure}

\paragraph{Throughput scaling with context length.}
We next evaluate the maximum throughput of each system as the context length scales from 128K to 1M tokens on GLM-5.2 and DeepSeek V3.2. At each context length, every system runs at its maximum batch size supported by the available KV-cache capacity (detailed in the next experiment).

Figure~\ref{fig:exp1_tps_vs_sq} shows that throughput decreases for all systems as context length grows, but \sysname maintains a clear advantage in the long-context regime. At 1M tokens, \sysname achieves 54 and 50 tokens/s on GLM-5.2 and DeepSeek V3.2, respectively, corresponding to $1.42\times$ and $1.61\times$ the throughput of SSD offloading, $1.74\times$ and $1.72\times$ that of DRAM offloading, and $6.0\times$ and $6.25\times$ that of HBM-only serving. Specifically:
\begin{itemize}[nosep,leftmargin=11pt]
\item \sysname's advantage over upper-tier memory grows with context length. As the context grows, the KV-cache footprint of each request increases proportionally, forcing HBM-only and DRAM-offloaded serving to progressively reduce their batch sizes. Consequently, \sysname's throughput advantage over HBM-only serving grows from $1.93\times$ and $1.76\times$ at 128K to $6.0\times$ and $6.25\times$ at 1M on GLM-5.2 and DeepSeek V3.2, respectively. A similar trend appears against DRAM offloading, where the advantage increases from $1.09\times$ and $1.03\times$ to $1.74\times$ and $1.72\times$. This suggests that the long-context throughput advantage of \sysname stems from its ability to sustain larger batches.
\item \sysname preserves the capacity benefit of SSDs while serving sparse KV accesses more efficiently.
Both SSD-based systems support substantially larger KV caches than HBM- or DRAM-based serving, but conventional SSD offloading remains constrained by fine-grained KV accesses. Across the evaluated context lengths, \sysname consistently outperforms SSD offloading, with the advantage reaching $2.53\times$ and $2.85\times$ at 512K on GLM-5.2 and DeepSeek V3.2, respectively. At 1M tokens, the gain narrows to $1.42\times$ and $1.61\times$ because context-dependent computation occupies a larger fraction of end-to-end decoding time; for example, the indexer (e.g., lightning indexer\cite{deepseekv32}) of sparse attention takes approximately $10\times$ longer than at 128K. Even so, \sysname continues to remain higher long-context serving throughput than conventional SSD offloading.
\end{itemize}


\paragraph{Batch size under long contexts.}
We evaluate the maximum batch size supported by the available KV-cache capacity on GLM-5.2 and DeepSeek V3.2 for each context length from 128K to 1M tokens, comparing HBM-only serving, DRAM offloading, and \sysname. These limits are determined by the KV-cache capacity remaining after allocating model weights and runtime activations. As shown in Figure~\ref{fig:support}, \sysname sustains substantially higher concurrency across all context lengths. At 128K tokens, \sysname supports batch sizes exceeding 100 on both models, compared with 46 and 59 for DRAM offloading and 8 and 16 for HBM-only serving on GLM-5.2 and DeepSeek V3.2, respectively. As the context length increases from 256K to 1M tokens, \sysname supports batch sizes of 64, 34, and 15 on GLM-5.2 and 78, 37, and 17 on DeepSeek V3.2. Even at 1M tokens, \sysname supports $3.00\times$ and $2.43\times$ the batch size of DRAM offloading, and $15.0\times$ and $8.5\times$ that of HBM-only serving on GLM-5.2 and DeepSeek V3.2, respectively.

\begin{figure}[t]
\centering
\includegraphics[width=\linewidth]{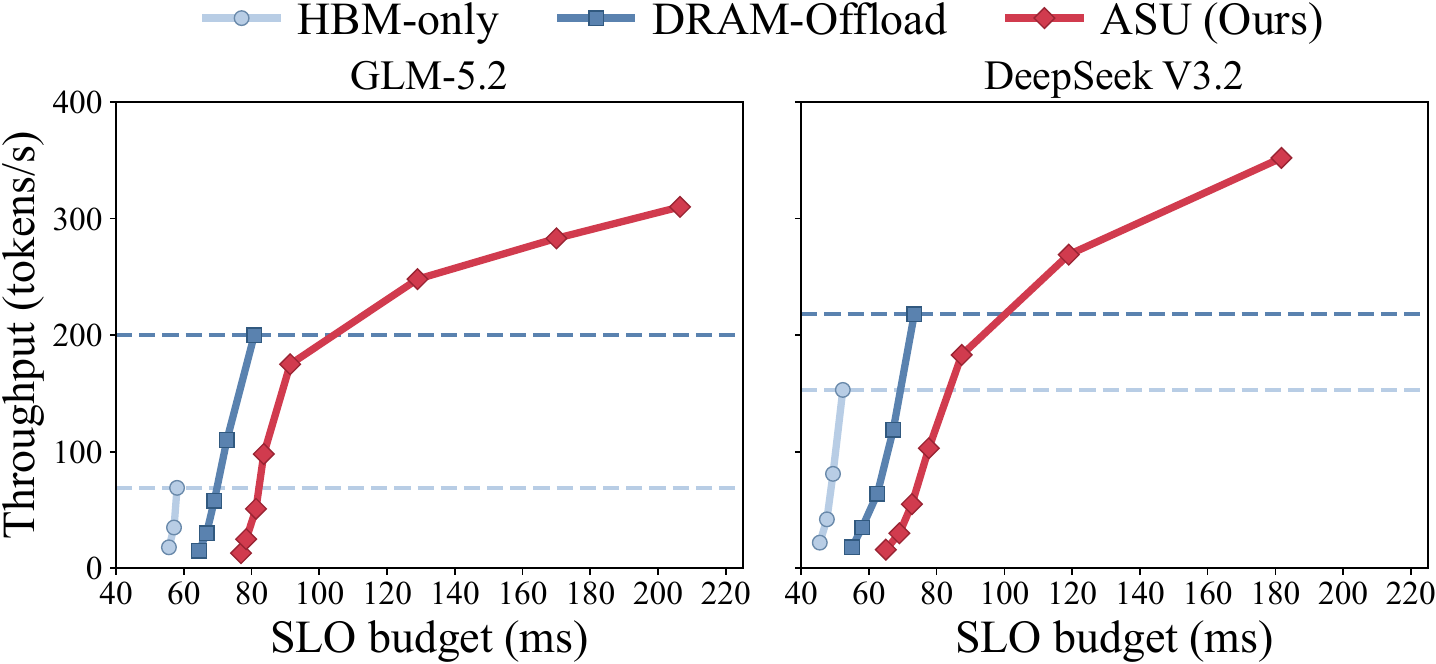}
\caption{Throughput-latency tradeoff of \sysname.}
\label{fig:tradeoff}
\end{figure}

\paragraph{Throughput-latency tradeoff.}
We evaluate the throughput-latency tradeoff of HBM-only serving, DRAM offloading, and \sysname on GLM-5.2 and DeepSeek V3.2 under different SLO budgets at a context length of 256K tokens. As shown in Figure~\ref{fig:tradeoff}, \sysname achieves lower throughput under tight SLO budgets due to the higher access latency of NAND flash compared with HBM and DRAM. However, \sysname targets throughput-oriented batched decoding. As the SLO budget relaxes, its larger KV-cache capacity allows it to exploit increasingly larger batches, while the throughput of HBM-only serving and DRAM offloading saturates due to capacity constraints. At around 200-ms SLO budget, \sysname delivering $1.5\times$ and $1.6\times$ the throughput of DRAM offloading, and $4.5\times$ and $2.2\times$ that of HBM-only serving.

\begin{figure}[t]
\centering
\includegraphics[width=0.98\linewidth]{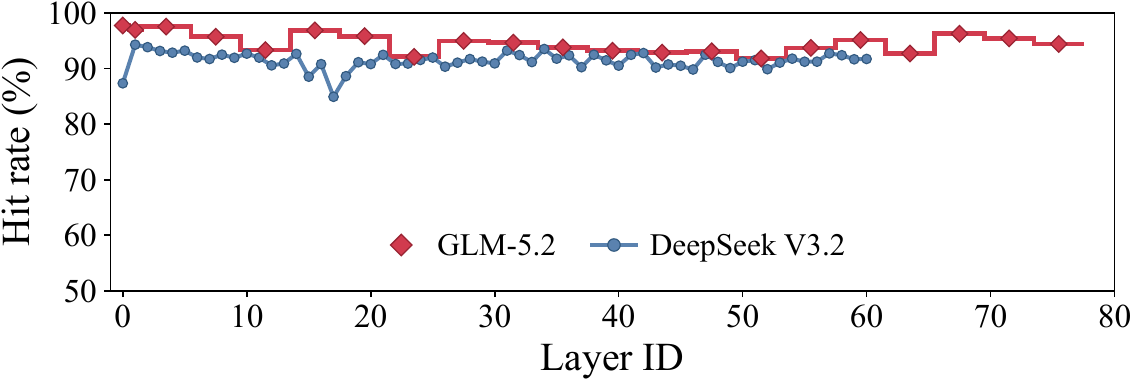}
\caption{KV-cache hit rates across layers.}
\label{fig:hitrate}
\end{figure}

\paragraph{KV-cache hit rate.}
We evaluate the per-layer KV-cache hit rate on GLM-5.2 and DeepSeek V3.2 using LongBench workloads, averaging the results over 256 decoding steps. We adopt an LRU policy that retains KV entries accessed during the previous 10 decoding steps. The hit rate measures the fraction of Top-$K$ selected KV entries already resident in HBM. Figure~\ref{fig:hitrate} shows the per-layer hit rates. Across all individual layers, GLM-5.2 and DeepSeek V3.2 achieve average hit rates of 94.42\% and 91.40\%, respectively, with minimum hit rates of 91.83\% and 84.92\%. These results demonstrate strong temporal locality across decoding steps and confirm that the 80\% hit rate assumed in \S\ref{sec:motivation_gap} provides a conservative estimate of SSD I/O demand.

\subsection{Cost Efficiency}
\begin{figure}[t]
\centering
\includegraphics[width=0.95\linewidth]{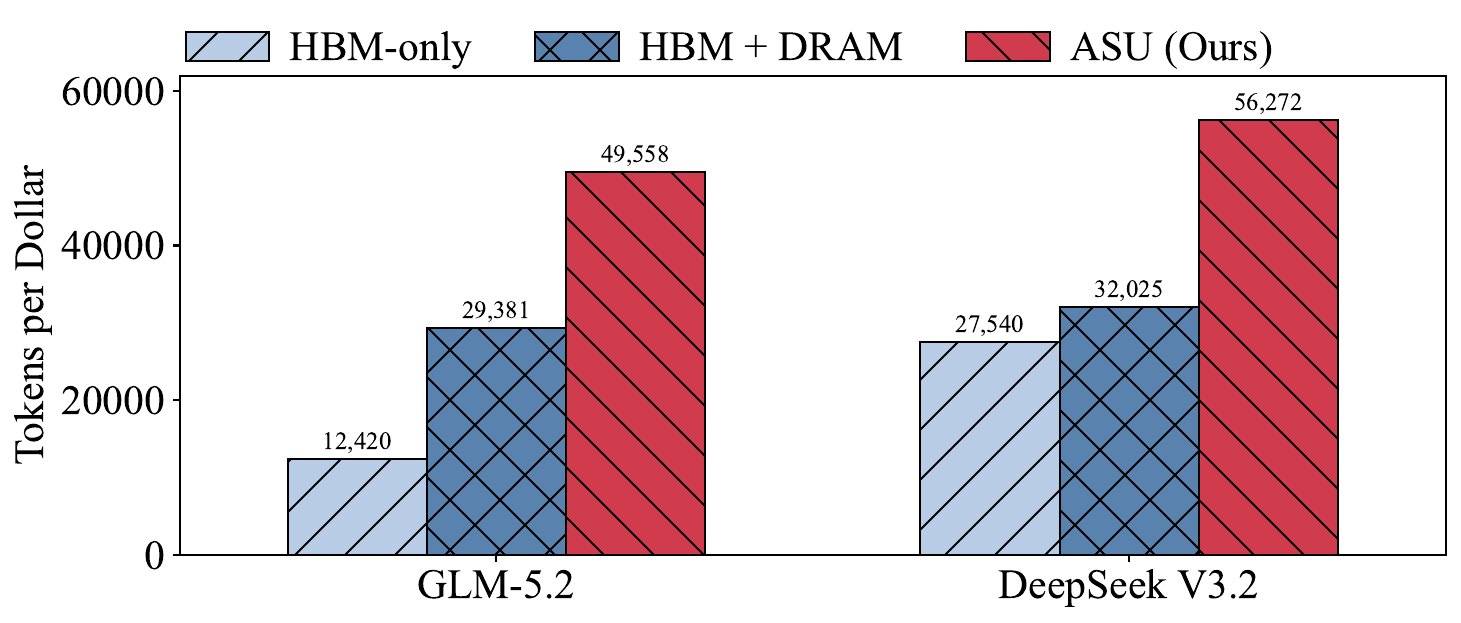}
\caption{Cost efficiency across different configurations.}
\label{fig:cost}
\end{figure}

We evaluate cost efficiency in \emph{tokens per dollar}, defined as output tokens per dollar of provisioned hardware cost. We use \$5/hour per accelerator based on H100 cloud pricing, \$0.0088/GB/hour for DRAM, and \$0.000082/GB/hour for NVMe SSD~\cite{aws_p4_instance,aws_ec2_pricing}. All configurations share the same accelerator cost. HBM-only serving uses $4\times144$~GB of HBM and DRAM offloading adds 512~GB of DRAM, whereas \sysname uses 7.68~TB of SSD capacity with two-way replication and no host DRAM for decoding; its storage cost is conservatively set to 4$\times$ the nominal price to cover replication and the controller in our evaluation for prototype estimation. Cost efficiency is calculated as $\mathrm{TPS}\times3600/\mathrm{hourly\ cost}$.

Figure~\ref{fig:cost} shows that \sysname achieves the highest cost efficiency on both models, even under the conservative $4\times$ storage cost assumption. On GLM-5.2, HBM-only serving, DRAM offloading, and \sysname achieve 12,420, 29,381, and 49,558 tokens/\$, respectively. On DeepSeek V3.2, they achieve 27,540, 32,025, and 56,272 tokens/\$, respectively. Equivalently, \sysname reduces cost per token by 74.9\% and 51.1\% compared with HBM-only serving, and by 40.7\% and 43.1\% compared with DRAM offloading on GLM-5.2 and DeepSeek V3.2, respectively. These gains result from higher serving throughput enabled by SSD capacity, without incurring additional host DRAM provisioning costs.

\subsection{Runtime Effectiveness}
\label{sec:eval_runtime}

In this section, we evaluate the effectiveness of the two software mechanisms in \sysname Runtime detailed in \S\ref{chap:runtime}.

\begin{figure}[t]
\centering
\includegraphics[width=0.95\linewidth]{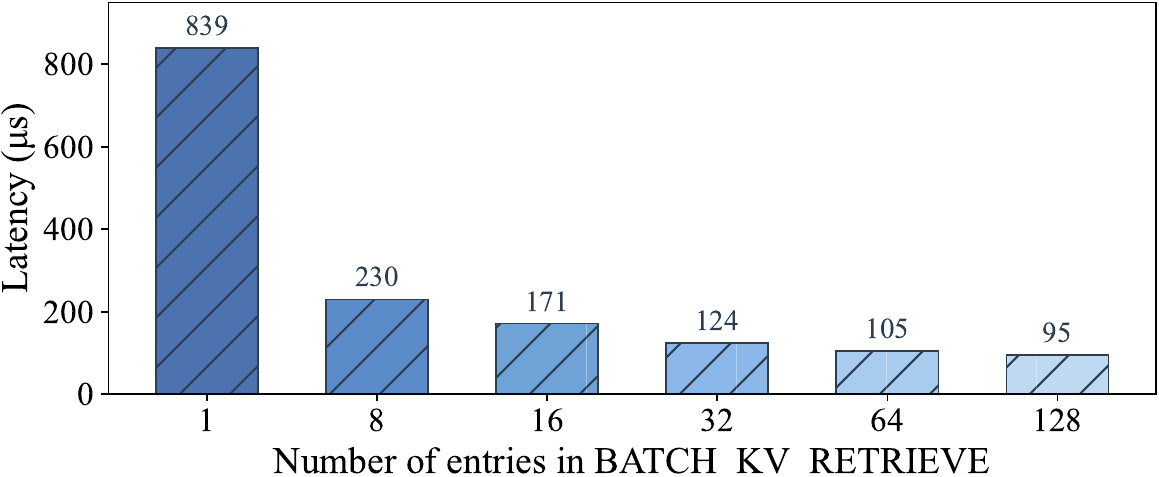}
\caption{Submission latency under different batch sizes.}
\label{fig:batch_scalability}
\end{figure}

\begin{figure}[t]
\centering
\includegraphics[width=\linewidth]{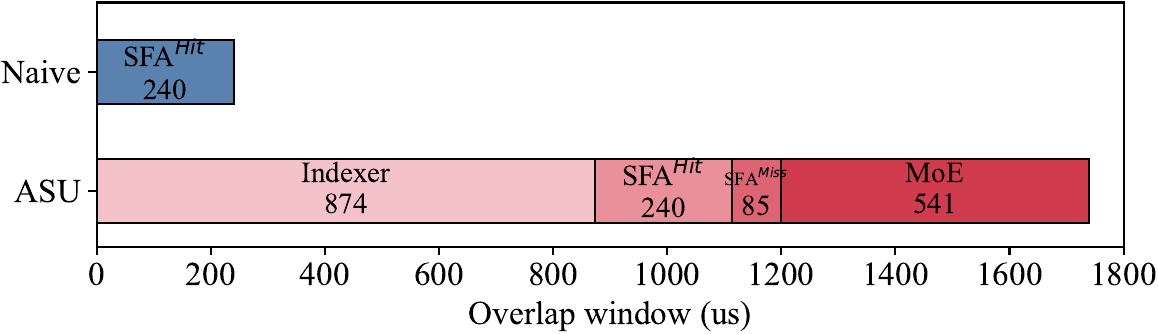}
\caption{Comparison of computation-I/O overlap window.}
\label{fig:exp_dmp}
\end{figure}

\paragraph{Effectiveness of connector.}
We evaluate how the \sysname connector reduces the host-device submission overhead of fine-grained KV accesses by batching. We vary the number of KV requests per \texttt{BATCH\_KV\_RETRIEVE} command and measure the time to submit the same number of requests; each entry keeps its own KV identifier and is decomposed into an independent request by the controller, so batching amortizes submission overhead without reducing device-side parallelism. As shown in Figure~\ref{fig:batch_scalability}, submission latency drops from 839~$\mu$s at batch size 1 to 230, 171, 124, and 105~$\mu$s at batch sizes 8, 16, 32, and 64, respectively, and reaches 95~$\mu$s at batch size 128, 88.7\% lower than submitting requests individually. The gain becomes marginal beyond 64, so \sysname uses 64 requests per command, capturing most of the benefit while keeping the command descriptor compact.

\paragraph{Effectiveness of scheduler.}
We evaluate the computation-I/O overlap window for KV retrieval on GLM-5.2. In the naive scheme, KV retrieval within one layer overlaps only with $\text{SFA}^{Hit}$, providing a 240~$\mu$s window. In contrast, \sysname overlaps retrieval with computation across layers, including Indexer, $\text{SFA}^{Hit}$, $\text{SFA}^{Miss}$, and MoE. As shown in Figure~\ref{fig:exp_dmp}, this expands the overlap window to 1740~$\mu$s (7.25$\times$). IndexShare lets four consecutive layers share Top-$K$ indices, so once the indices are available, \sysname prefetches the KV entries of the subsequent three layers; their SFA and MoE stages provide an 866~$\mu$s overlap window per layer (3.61$\times$) for the prefetched I/O. Since each KV entry occupies about 1~KB while NAND reads operate at 4~KB pages, \sysname co-locates the these KV entries to reduce read amplification.

\subsection{Resource Utilization}

\begin{figure}[t]
\centering
\includegraphics[width=0.98\linewidth]{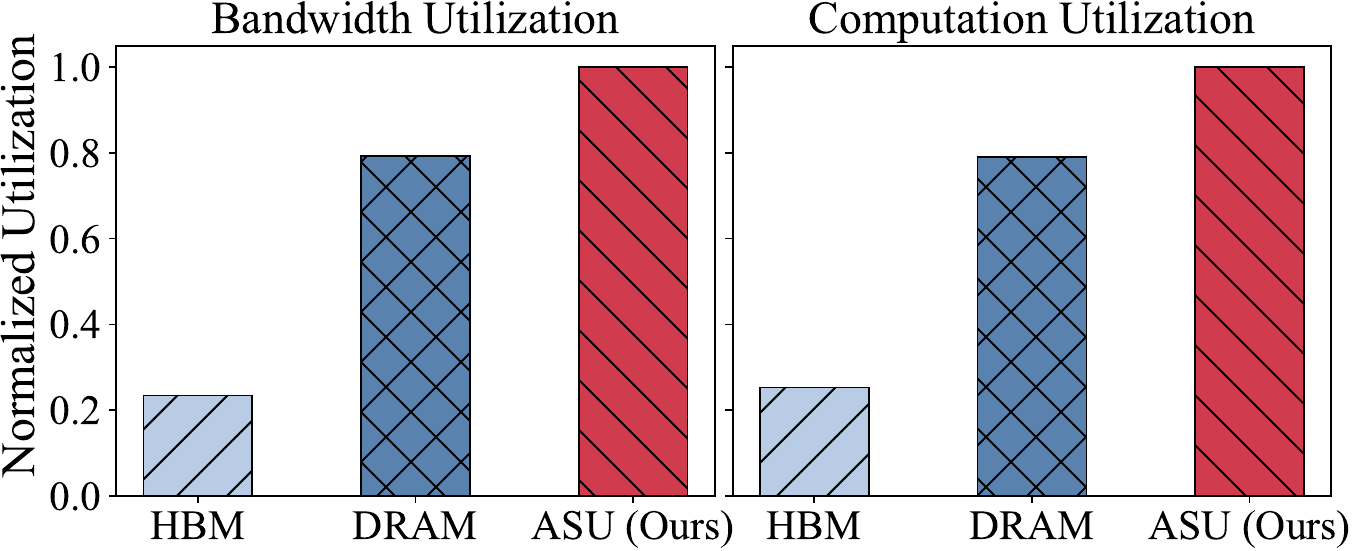}
\caption{Bandwidth and compute utilization comparison.}
\label{fig:utilization}
\end{figure}

We further examine how the serving concurrency enabled by each memory/storage tier affects resource utilization during sparse decoding. Figure~\ref{fig:utilization} reports HBM bandwidth and NPU compute utilization normalized to the highest value observed across the three systems. \sysname achieves the highest value for both metrics, while DRAM offloading reaches 79.3\% and 79.0\% of \sysname's bandwidth and compute utilization, respectively, and HBM-only serving reaches only 23.4\% and 25.2\%. The difference primarily comes from achievable batch size: the capacity limits of HBM and DRAM reduce the amount of concurrent work available to utilize memory bandwidth and accelerator compute. By supporting larger serving batches, \sysname exposes more parallel work and therefore makes more effective use of both storage bandwidth and accelerator compute.

\subsection{Ablation Study}
\label{sec:ablation}

\begin{table}[t]
\centering
\small
\setlength{\tabcolsep}{4pt}
\begin{tabular}{lccccc}
\toprule
Configuration
& Baseline
& Raw \sysname
& Replica.
& Batch
& DMP \\
\midrule
Throughput
& 1.0$\times$
& 1.3$\times$
& 2.0$\times$
& 2.2$\times$
& 2.4$\times$ \\
\bottomrule
\end{tabular}
\caption{Ablation study of \sysname's hardware and mechanisms.}
\label{tab:ablation}
\end{table}

We conduct a progressive ablation under GLM-5.2, 256K context, and batch size 64, incrementally enabling the hardware and software mechanisms to examine their respective benefits (Table~\ref{tab:ablation}). Although our \sysname prototype achieves more than 2$\times$ the IOPS of the baseline SSD, replacing the baseline SSD with \sysname hardware (\S\ref{chap:architecture}) alone yields a 1.3$\times$ end-to-end throughput improvement. This gap suggests that increasing raw IOPS alone is insufficient to achieve proportional serving throughput gains. Enabling intra-device replication (\S\ref{sec:kv_replica_latency_control}) and contention-aware routing further increases throughput to 2.0$\times$ the baseline. The software mechanisms provide additional gains by reducing submission overhead and improving computation-I/O overlap. Specifically, batched KV submission (\S~\ref{sec:kv_request_management}) increases throughput to 2.2$\times$ the baseline, while enabling DMP (\S~\ref{sec:dual_pipeline}) further improves throughput to approximately 2.4$\times$ the baseline.
\section{Related Work}

\paragraph{Sparse attention and KV-cache offloading.}
Sparse attention reduces long-context inference costs by selecting a subset of historical KV-cache states for decoding. DeepSeek Sparse Attention, GLM Sparse Attention, MiniMax Sparse Attention, and Mimo HySparse~\cite{deepseekv32,glm52,lai2026minimaxsparseattention,gao2026mimosparse} explore the full-store, sparse-read pattern of KV selection. Recent works, such as ECHO, SAC, and ESS~\cite{ma2026sacdisaggregatedkvcache,chen2025essoffloadcentriclatentcachemanagement,echo}, utilize this pattern to offload decode-time KV-cache to DRAM. As context length and serving concurrency continue to grow, however, the capacity and cost of provisioning DRAM at multi-terabyte scale become substantial. In contrast, \sysname extends this pattern to SSDs through hardware-software co-design.

\paragraph{SSD-backed KV-cache serving.}
Mooncake, LMCache, CachedAttention, and IMPRESS manage prefill KV cache across memory and storage tiers, primarily targeting prefix reuse and cross-request caching~\cite{qin2024mooncake,liu2025lmcacheefficientkvcache,gao2024cost,chen2025impress}. For decoding-time KV-cache access, SolidAttention designs the sparse attention algorithms and the storage management for memory-constrained PCs~\cite{zheng2026solidattention}. SWARM exploits KV co-activation through cross-SSD placement, replication, and load balancing~\cite{wang2026swarm}. These systems demonstrate the feasibility of SSD-backed KV serving, but largely build on conventional block SSDs. In contrast, \sysname redesigns the SSD controller and flash backend for DC-scale decoding.

\paragraph{Emerging storage technologies.}
Flash media are evolving rapidly toward lower latency, higher bandwidth, and finer-grained access for AI workloads. Kioxia's XL-FLASH and Samsung's zNAND-O exemplify this trend toward lower-latency and higher-bandwidth flash media~\cite{kioxia2026superhighiops,samsung2026znando}. Beyond conventional NVMe SSDs, high-bandwidth flash (HBF) is proposed as a new storage tier that combines much larger capacity than HBM with substantially higher bandwidth than conventional flash storage. Recent work, including H3, HMA, and FLINT, explore HBF to expand the effective memory capacity for LLM~\cite{ha2026h,atassi2026hardware,oliveira2026flint}. Extending \sysname to these technologies remains promising directions in our future work.

\section{Conclusion}

This paper presents \sysname and \sysname Runtime, co-designed for high-throughput, DC-scale sparse KV decoding. \sysname adopts a high-throughput controller and a contention-aware flash backend, while \sysname Runtime uses a connector that batches KV requests and a scheduler that overlaps retrieval with computation. Our real-device prototype integrated with vLLM substantially improves long-context decoding throughput and cost efficiency, demonstrating the potential of storage to enable longer-context, higher-throughput AI serving.
\section*{Acknowledgments}
We thank our shepherd and the anonymous FAST reviewers for their suggestions. This work was conducted at Huawei Technologies Co., Ltd., and we are grateful to our colleagues for their support. 
\bibliographystyle{plain}
\bibliography{references}
\end{document}